\documentclass{article}

\PassOptionsToPackage{numbers,sort&compress}{natbib}
\usepackage[main,final]{neurips_2026}

\usepackage[utf8]{inputenc} 
\DeclareUnicodeCharacter{00AC}{\ensuremath{\neg}}
\DeclareUnicodeCharacter{00B7}{\ensuremath{\cdot}}
\DeclareUnicodeCharacter{00D7}{\ensuremath{\times}}
\DeclareUnicodeCharacter{2013}{--}
\DeclareUnicodeCharacter{2014}{---}
\DeclareUnicodeCharacter{2018}{`}
\DeclareUnicodeCharacter{2019}{'}
\DeclareUnicodeCharacter{201C}{``}
\DeclareUnicodeCharacter{201D}{''}
\DeclareUnicodeCharacter{2192}{\ensuremath{\rightarrow}}
\DeclareUnicodeCharacter{2194}{\ensuremath{\leftrightarrow}}
\DeclareUnicodeCharacter{2200}{\ensuremath{\forall}}
\DeclareUnicodeCharacter{2203}{\ensuremath{\exists}}
\DeclareUnicodeCharacter{2208}{\ensuremath{\in}}
\DeclareUnicodeCharacter{2223}{\ensuremath{\mid}}
\DeclareUnicodeCharacter{2227}{\ensuremath{\wedge}}
\DeclareUnicodeCharacter{2228}{\ensuremath{\vee}}
\DeclareUnicodeCharacter{2260}{\ensuremath{\neq}}
\DeclareUnicodeCharacter{2264}{\ensuremath{\le}}
\DeclareUnicodeCharacter{2265}{\ensuremath{\ge}}
\usepackage[T1]{fontenc}    
\usepackage{hyperref}       
\usepackage{url}            
\usepackage{booktabs}       
\usepackage{array}          
\usepackage{colortbl}       
\usepackage{amsmath}        
\usepackage{amsfonts}       
\usepackage{fvextra}        
\usepackage{graphicx}       
\usepackage{subcaption}     
\usepackage{float}          
\usepackage{algorithm}      
\usepackage{algpseudocode}
\usepackage{tikz}           
\usetikzlibrary{arrows.meta,positioning}
\usepackage{enumitem}
\setlist[itemize]{leftmargin=1.3em,rightmargin=0pt,labelsep=0.4em,itemsep=1pt,topsep=2pt,parsep=0pt,partopsep=0pt}
\setlist[enumerate]{leftmargin=1.5em,rightmargin=0pt,labelsep=0.4em,itemsep=1pt,topsep=2pt,parsep=0pt,partopsep=0pt}
\usepackage{nicefrac}       
\usepackage{microtype}      
\usepackage{xcolor}         
\usepackage{xspace}         
\newcommand{\rev}[1]{#1}
\newenvironment{revblock}{}{}
\newcommand{\taskname}{Formal Specification Synthesis\xspace}
\newcommand{\tasknameemph}{\emph{Formal Specification Synthesis}\xspace}
\newcommand{\llmspecalign}{\emph{LLM Specification Alignment}\xspace}
\newcommand{\tdcv}{\emph{Validation Feedback}\xspace}
\newcommand{\tdpv}{\emph{Verification Feedback}\xspace}
\newcommand{\compvalrate}{\emph{Validation Pass Rate}\xspace}
\newcommand{\proofvalrate}{\emph{Verification Pass Rate}\xspace}
\newcommand{\techname}{\textsc{SpecBridge}\xspace}

\newcommand{\twoline}[2]{\begin{tabular}[c]{@{}c@{}}#1\\#2\end{tabular}}
\newif\ifshowchanges
\showchangestrue

\title{\techname: Learning Natural-Language Formalization Plans for the \taskname Task}

\author{%
  Wenjie Zhang\textsuperscript{1}, Yun Lin\textsuperscript{2,\dag},
  Zining He\textsuperscript{2}, Meiqi Wu\textsuperscript{2},
  Jin Song Dong\textsuperscript{1} \\
  \normalfont\textsuperscript{1}National University of Singapore\quad
  \textsuperscript{2}Shanghai Jiao Tong University \\
  \normalfont\textsuperscript{\dag}Corresponding author:
  \href{mailto:lin_yun@sjtu.edu.cn}{\texttt{lin\_yun@sjtu.edu.cn}}%
}

\begin{document}

\maketitle

\begin{abstract}
LLMs now generate large amounts of usable code, but formal verification can certify it only against a specification, and in practice the intended specification usually exists only as an informal natural-language comment. We study \tasknameemph: given a natural-language requirement and a fixed formal signature, synthesize a Lean specification of the intended input-output relation. Direct LLM translation makes formalization choices, such as relation shape, guard scope, and collection semantics, implicitly in one step, and often yields plausible but under-constrained specifications. We present \techname, which introduces a \emph{learned intermediate representation}, the Natural-Language Formalization Plan (NLFP), before Lean generation. A fixed NLFP grammar gives each formalization choice an explicit slot (e.g., soundness, coverage, and multiplicity obligations); what is learned are reusable formalization instructions in the prompts that write and read NLFPs. Learning these instructions lacks supervision in two ways. No plan annotations exist, so plans are supervised by \emph{reconstruction}: reference specifications are encoded into NLFPs and decoded back by a shared decoder, so a plan is adequate only if the reference can be rebuilt from it. Equivalence between specifications is rarely provable, so \techname approximates semantic similarity to the reference on testcases derived from a canonical program: \emph{validation feedback} runs the specification as executable pre/post-condition checks, and \emph{verification feedback} uses Lean proofs to check that it accepts correct outputs and rejects corrupted ones. On CLEVER, \techname improves over few-shot + CoT by 6.1, 15.2, and 28.4 percentage points in LLM-judged specification alignment and in validation and verification pass rates, and its learned prompts transfer across LLM backends and to VERINA.
\end{abstract}

\section{Introduction}

LLMs can generate entire systems from requirement documents~\citep{kong2026arc}, but the resulting code still needs verification. Generated tests help select, rank, and repair candidate programs~\citep{li2022alphacode,chen2023codet,liu2023evalplus,mundler2024swtbench,dong2025contested}, and requirement-driven tests provide project-specific validation~\citep{qi2026intentiontest,qi2026behavioral}. Tests cover only the inputs they exercise. Refinement-based systems such as Refine4LLM use a \emph{formal specification} to guide and verify program generation~\citep{cai2025automated}. A proof establishes that the program satisfies the specification, so the guarantee depends on whether the specification captures the intended requirement.

\begin{figure}[t]
  \centering
  \includegraphics[width=\textwidth]{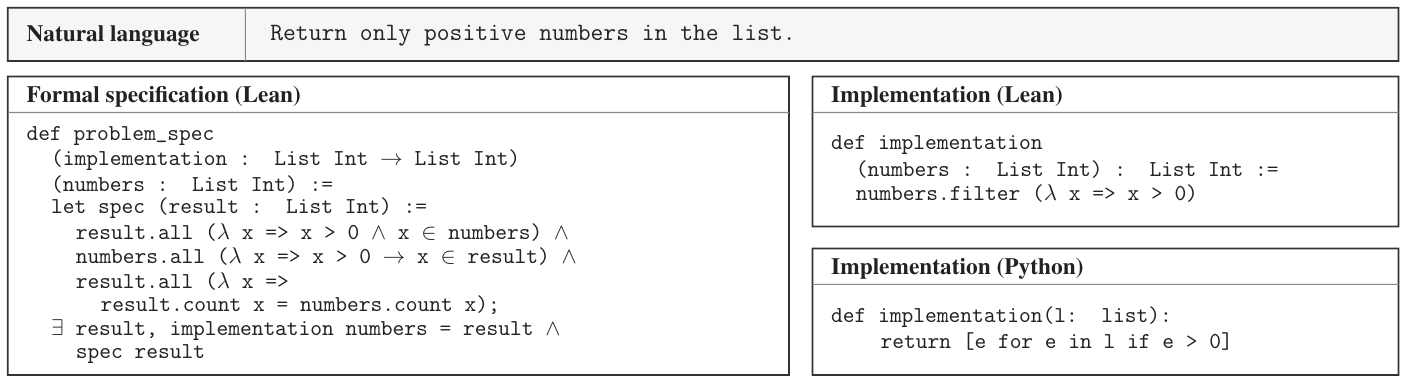}
  \caption{An example from the CLEVER benchmark. Top: the natural-language requirement; left: the corresponding Lean formal specification; right: Lean and Python implementations. A one-sentence requirement corresponds to a three-clause specification.}
  \label{fig:intro-example}
\end{figure}

In practice, developers write specifications in natural language; these are usually informal, and many assumptions stay implicit. Figure~\ref{fig:intro-example} shows an example from the CLEVER benchmark~\citep{thakur2025clever}. The requirement is a single sentence, ``Return only positive numbers in the list'', while the Lean specification needs three clauses: every output element is positive and comes from the input; every positive input element appears in the output; and every output element occurs as many times as in the input. The last two are not mentioned in the requirement, yet they decide whether the specification is correct.

Automatically turning such natural-language requirements into formal specifications is the \tasknameemph task: given a natural-language requirement and a fixed formal signature, synthesize a formal specification that precisely captures the intended input-output relation. We ground our study in Lean, whose dependent types, first-order constraints, and inductive predicates make it a practical target. The core difficulty is a \emph{representation gap}: when an LLM translates a requirement directly, it must turn informal prose into valid Lean in a single step and simultaneously determine the predicate structure, quantifier scopes, and edge cases. Because these formalization choices stay implicit, the resulting specifications are often plausible but under-constrained, and the same requirement is formalized differently from one model to another.

To close this gap, we propose \techname, a reconstruction-guided framework that separates formalization decisions from Lean generation. At its core is the Natural-Language Formalization Plan (NLFP), an intermediate representation written in structured natural language that explicitly records formalization choices, such as relation shape, guard placement, and collection behavior, before any Lean is generated. A generator writes the NLFP from the requirement, and a decoder translates the NLFP into Lean. \techname learns how to fill in each part of an NLFP so that the decoder translates it faithfully, and stores this knowledge as instructions in the prompts that write and read NLFPs.

Realizing this idea raises two technical challenges. The first is \emph{missing plan supervision}: NLFPs exist in no dataset, and CLEVER provides only 161 reference specifications. \techname supervises plans by \emph{reconstruction}: a plan need not match an annotation, only suffice to rebuild the reference. An encoder writes an NLFP from each reference specification and a shared decoder translates it back (\(\text{formal}\rightarrow\text{NLFP}\rightarrow\text{formal}\)); whatever the rebuilt specification loses, such as a count clause or a guard, exposes a missing instruction. A generator writes NLFPs from requirements through the same decoder (\(\text{natural language}\rightarrow\text{NLFP}\rightarrow\text{formal}\)), and comparing its plan with the one encoded from the reference locates its wrong decisions.

The second challenge is a \emph{feedback bottleneck}: full equivalence between specifications is rarely provable, and a failed check seldom reveals whether an error is semantic, syntactic, or stylistic. \techname instead checks specifications on concrete behaviors: the canonical program supplies expected outputs, corrupting them yields wrong ones, and a correct specification must accept the former and reject the latter. \tdcv checks this cheaply through executable Python pre/post-conditions, \tdpv proves it in Lean with kernel-checked evidence, and \llmspecalign judges the specification against the task and the reference. Because each failure is tied to a testcase and a path, a reflection LLM attributes it to the encoder, generator, or decoder prompt and revises that prompt; the same signals serve as our evaluation protocol.

On CLEVER, \techname improves over a few-shot + chain-of-thought (CoT) baseline by 6.1, 15.2, and 28.4 percentage points in \llmspecalign, \compvalrate, and \proofvalrate. The learned prompts transfer across LLM backends and, without further refinement, from CLEVER to VERINA. Ablations show that reconstruction, prompt refinement, and testcase feedback each contribute. In summary, this paper makes the following contributions:
\begin{itemize}
  \item \techname, a reconstruction-guided framework that learns NLFPs, an intermediate representation bridging natural-language requirements and formal specifications.
  \item A multi-layer evaluation protocol combining \llmspecalign with \tdcv and \tdpv, used for both training and evaluation.
  \item An implementation and evaluation showing consistent gains over baselines, across LLM backends and datasets.
\end{itemize}

Source code, demonstrations, datasets, results, and supplementary materials are available on the project site: \url{https://sites.google.com/view/specbridge}.

\section{Motivating Example}
\label{sec:motivating-example}

\begin{figure}[t]
  \centering
  \includegraphics[width=\linewidth]{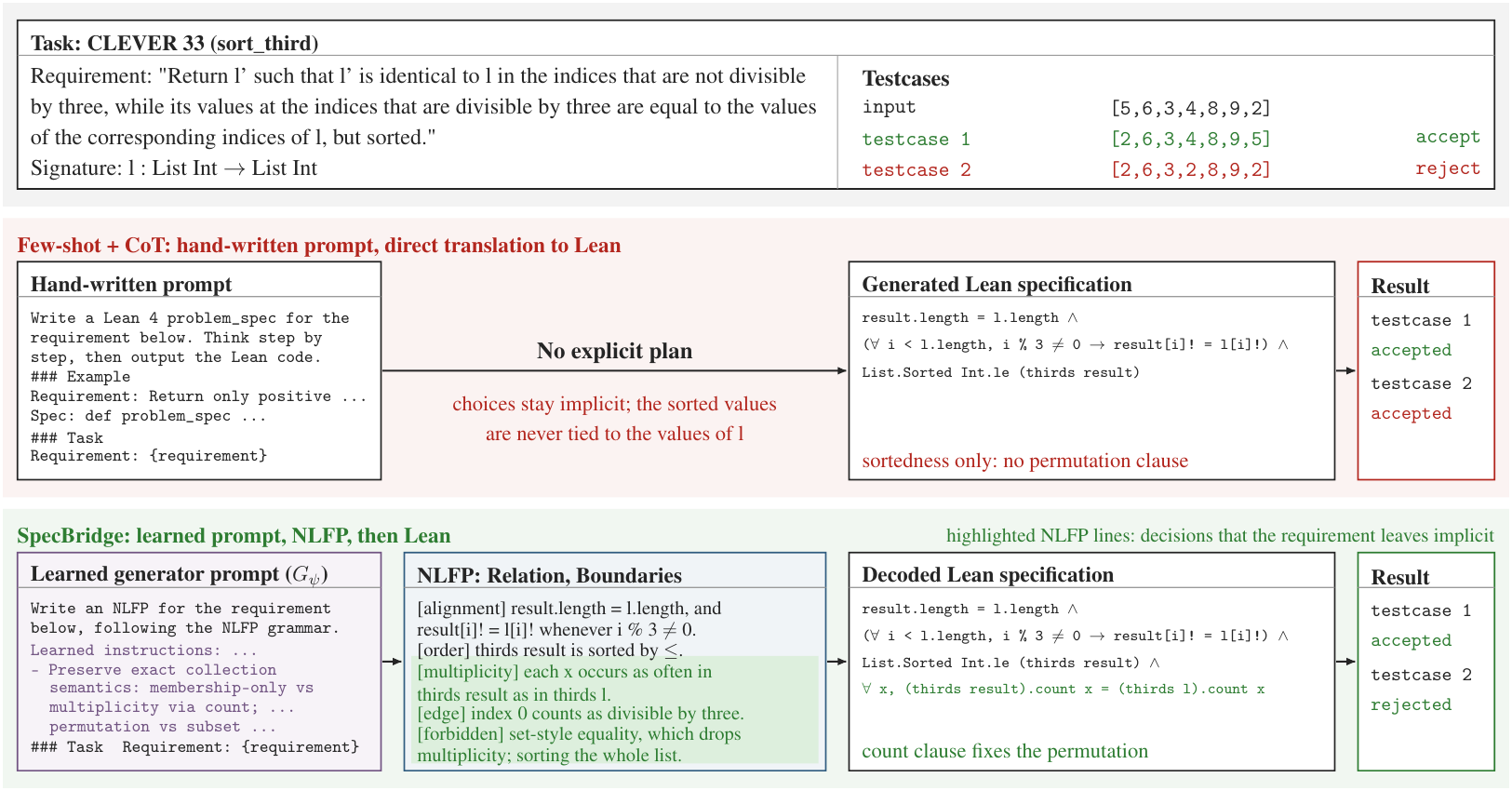}
  \caption{Few-shot + CoT and \techname on CLEVER task 33. The baseline specification has no permutation constraint and accepts the corrupted output of testcase~2. The NLFP makes implicit decisions explicit (highlighted); its multiplicity obligation yields the count clause that rejects it. \texttt{thirds xs} denotes the values of \texttt{xs} at positions divisible by three; NLFP lines follow the logged plan in the grammar of Figure~\ref{fig:nlfp-dsl}.}
  \label{fig:motivation-example}
\end{figure}

We use task 33 of CLEVER~\cite{thakur2025clever} to show how direct translation can miss a constraint that formalization requires, and how an NLFP written under learned instructions avoids it. The task, \texttt{sort\_third}, takes \texttt{l : List Int} and returns a list that ``is identical to \texttt{l} in the indices that are not divisible by three, while its values at the indices that are divisible by three are equal to the values of the corresponding indices of \texttt{l}, but sorted''. For \texttt{l = [5, 6, 3, 4, 8, 9, 2]}, the values at positions 0, 3, and 6 are 5, 4, and 2, so the correct output is \texttt{[2, 6, 3, 4, 8, 9, 5]} (testcase~1). A correct specification must also reject \texttt{[2, 6, 3, 2, 8, 9, 2]} (testcase~2), which keeps the other positions and is sorted at positions 0, 3, and 6 but holds 2 three times (Figure~\ref{fig:motivation-example}).

\paragraph{Few-shot + CoT.} The CLEVER baseline gives an LLM a hand-written few-shot prompt and generates Lean directly (upper row of Figure~\ref{fig:motivation-example}). Its specification requires equal length, copied positions, and \texttt{List.Sorted Int.le} on the values at positions divisible by three. It type-checks but accepts testcase~2: ``equal to the values \ldots{} of \texttt{l}, but sorted'' is formalized as sortedness alone. The missing knowledge is that sorting a group of values yields a sorted \emph{permutation} of them; sortedness alone is satisfied by dropping or duplicating values.

\paragraph{NLFP.} In \techname, a generator first writes an NLFP in the grammar of Figure~\ref{fig:nlfp-dsl}, and a decoder translates it into Lean (lower row). The plan restates the requirement as \texttt{[alignment]} and \texttt{[order]} obligations and makes explicit what the requirement leaves implicit (highlighted): a \texttt{[multiplicity]} obligation that each value occurs at those positions of the output as often as in \texttt{l}, an \texttt{[edge]} note that index 0 counts as divisible by three, and \texttt{[forbidden]} notes against set-style equality and against sorting the whole list. The decoder turns the multiplicity obligation into a count clause, which rejects testcase~2.

\paragraph{Prompt refinement.} What the plan states is learned. The refined generator prompt of the fold that holds out this task contains the instruction ``Preserve exact collection semantics: membership-only vs multiplicity via \texttt{count} \ldots; permutation vs subset \ldots''. It states no rule for sorting, but it requires every plan to decide whether an output collection is a permutation of, a subset of, or merely drawn from the input; the multiplicity obligation is the plan's answer for this task.

\paragraph{Comparison.} The two methods differ in where the permutation decision is made and what determines it. The baseline makes it implicitly while emitting Lean, and its prompt never raises it; in \techname, the NLFP gives it a line of its own, and the learned prompt determines what that line says. Both matter: removing prompt refinement lowers the verification pass rate from 0.87 to 0.63 (Table~\ref{tab:rq2-ablation}), and the closest variant without an NLFP, which refines Lean specifications directly, reaches 0.80 but has the lowest alignment, 0.54 (Table~\ref{tab:rq1-baselines}).

\paragraph{Overview.} \techname operates in two stages (Figure~\ref{fig:method-training}). In the \emph{learning stage}, the encoder, generator, and decoder prompts are refined on training tasks that have reference specifications. In the \emph{deployment stage} (Section~\ref{sec:method}), the learned generator and decoder formalize a new requirement, and Lean compilation errors are returned to the decoder for repair, as for every compared method.

\section{Method}
\label{sec:method}

\subsection{Problem Formulation}

We define \tasknameemph as the problem of generating a formal specification \(y\) from a natural-language task input \(x\). We instantiate the task in Lean, following the first stage of the CLEVER benchmark: synthesizing a Lean \texttt{problem\_spec} from a natural-language task description and a fixed formal signature.

Each training instance is \((x_i, y_i, \sigma_i, c_i, T_i)\), where \(x_i\) is the natural-language task, \(y_i\) is the reference specification, \(\sigma_i\) is the formal signature and local declaration context, \(c_i\) is the canonical program (in Python), and \(T_i\) is a set of input-output testcases. The objective is to learn a mapping \((x,\sigma)\rightarrow \hat{y}\) that produces a high-quality formal specification for unseen tasks. At inference time, the forward generator receives only \(x\) and \(\sigma\); reference specifications, canonical programs, and testcases are used only to construct training feedback and held-out evaluation signals.

\begin{figure}[t]
  \centering
  \includegraphics[width=\textwidth]{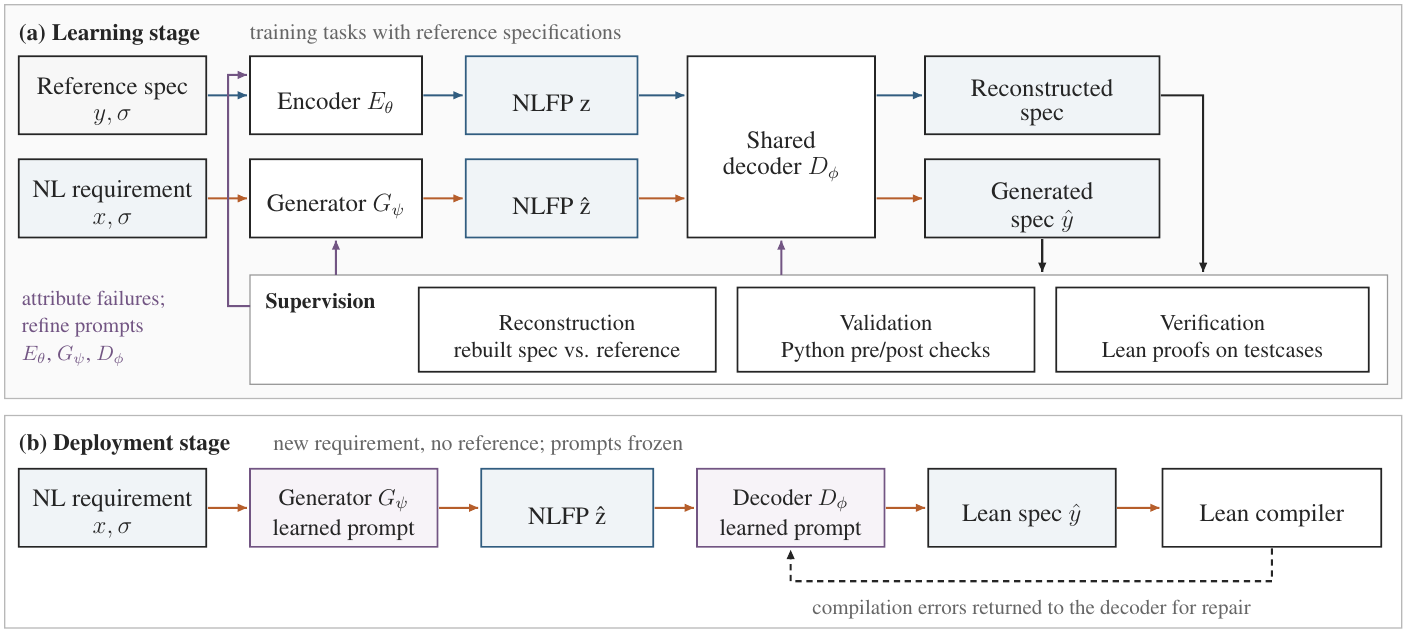}
  \caption{\techname overview. (a) Learning stage: on training tasks, the encoder writes an NLFP from the reference specification (blue, auto-encoding path) and the generator writes one from the requirement (orange, task-generation path); a shared decoder renders both into Lean. Reconstruction, validation, and verification failures are attributed to the encoder, generator, or decoder prompt, and each prompt is refined with new instructions. (b) Deployment stage: for a new requirement, the frozen generator and decoder produce an NLFP and a Lean specification, and Lean compilation errors are returned to the decoder for repair.}
  \label{fig:method-training}
\end{figure}

\subsection{NLFPs and Reconstruction-Guided Learning}

\paragraph{The NLFP language.} Given a signature \(\sigma\) fixing the inputs, their Lean types, the result type, and available helpers, a Natural-Language Formalization Plan is written in the five-module language of Figure~\ref{fig:nlfp-dsl}. \emph{Signature} binds the inputs and the result to \(\sigma\); \emph{Definitions} names helper notions and the Lean helpers they use; \emph{Relation} states the specification as obligations, each with a kind, an optional guard, binders that range explicitly over indices, elements, or a type, and a claim; \emph{Boundaries} notes edge cases, forbidden rewrites, and how ambiguous wording is read; \emph{Scaffold} lists Lean operators to use or avoid. The structure is fixed, while claims and definitions are natural language that quotes names from \(\sigma\). The encoder and the generator write plans in this language, and the decoder reads them as text; the grammar is a convention stated in the prompts, not parsed. The NLFP is thus a \emph{learned intermediate representation}: the grammar fixes \emph{where} and in \emph{which form} each decision is recorded; \emph{what} to write is learned as instructions in the prompts \(E_\theta\), \(G_\psi\), and \(D_\phi\). The \emph{multiplicity} obligation in Figure~\ref{fig:nlfp-dsl}, for example, is the decision that separates the two specifications in Figure~\ref{fig:motivation-example}.

\providecommand{\nt}[1]{\(\langle\)\textit{#1}\(\rangle\)}
\providecommand{\kw}[1]{\textsf{#1}}
\begin{figure}[t]
  \centering\scriptsize
  \renewcommand{\kw}[1]{\textbf{#1}}%
  \providecommand{\code}[1]{{\fontfamily{zi4}\selectfont #1}}%
  \setlength{\fboxsep}{4pt}
  \newsavebox{\nlfpgrammar}\newsavebox{\nlfpexamples}
  \sbox{\nlfpgrammar}{\begin{minipage}[t]{\dimexpr0.41\linewidth-2\fboxsep-2\fboxrule\relax}
    \textbf{(a) Grammar}\par\smallskip
    \setlength{\tabcolsep}{2pt}
    \begin{tabular}{@{}r@{\;}c@{\;}>{\raggedright\arraybackslash}p{0.66\linewidth}@{}}
      \nt{nlfp} & ::= & \nt{signature} [\nt{definitions}] \nt{relation} [\nt{boundaries}] [\nt{scaffold}] \\
      \nt{signature} & ::= & \kw{Signature:} \nt{input}\(^{+}\) \nt{result} \\
      \nt{input} & ::= & \kw{Input} \nt{var} \kw{:} \nt{type} [\kw{--} \nt{text}] \\
      \nt{result} & ::= & \kw{Result} \nt{var} \kw{:} \nt{type} [\kw{--} \nt{text}] \\
      \nt{definitions} & ::= & \kw{Definitions:} \nt{definition}\(^{+}\) \\
      \nt{definition} & ::= & \kw{Define} \nt{name} \kw{as} \nt{text} [\kw{using} \nt{anchor}] \\
      \nt{relation} & ::= & \kw{Relation:} \nt{obligation}\(^{+}\) \\
      \nt{obligation} & ::= & \kw{[}\nt{kind}\kw{]} [\kw{Assuming} \nt{text}\kw{,}] \nt{binder}\(^{*}\) \nt{claim} \\
      \nt{kind} & ::= & \kw{soundness} \(\mid\) \kw{coverage} \(\mid\) \kw{multiplicity} \(\mid\) \kw{order} \(\mid\) \kw{alignment} \(\mid\) \kw{case} \(\mid\) \kw{recursion} \\
      \nt{binder} & ::= & (\kw{for every} \(\mid\) \kw{there exists}) \nt{witness} \{\kw{and} \nt{witness}\}\kw{,} \\
      \nt{witness} & ::= & \kw{index} \nt{name} \kw{of} \nt{var} \(\mid\) \kw{element} \nt{name} \kw{of} \nt{var} \(\mid\) \nt{name} \kw{:} \nt{type} \\
      \nt{boundaries} & ::= & \kw{Boundaries:} \nt{note}\(^{+}\) \\
      \nt{note} & ::= & (\kw{[edge]} \(\mid\) \kw{[forbidden]} \(\mid\) \kw{[ambiguous]}) \nt{text} \\
      \nt{scaffold} & ::= & \kw{Scaffold:} \nt{hint}\(^{+}\) \\
      \nt{hint} & ::= & (\kw{Use} \(\mid\) \kw{Avoid}) \nt{anchor} [\kw{for} \nt{text}] \\
    \end{tabular}\par\smallskip
    \par\smallskip
    Each \nt{input}, \nt{definition}, \nt{obligation}, \nt{note}, and \nt{hint} occupies its own line. \nt{var} and \nt{type} are names and Lean types in \(\sigma\); \nt{anchor} is a helper or Lean operator; \nt{name}, \nt{text}, and \nt{claim} are natural language that may quote them.
  \end{minipage}}%
  \sbox{\nlfpexamples}{\begin{minipage}[t]{\dimexpr0.57\linewidth-2\fboxsep-2\fboxrule\relax}
    \textbf{(b) Examples}\par\smallskip
    \setlength{\tabcolsep}{2pt}\renewcommand{\arraystretch}{0.95}
    \begin{tabular}{@{}>{\raggedright\arraybackslash}p{\linewidth}@{}}
      \rowcolor{black!12}\textbf{Signature} \\
      \kw{Input} \code{numbers : List Rat} -- compared by position, not by value \\
      \kw{Result} \code{result : Option String} -- \code{none} only for an empty list \\
      \rowcolor{black!12}\textbf{Definitions} \\
      \kw{Define} \code{close} \kw{as} two positions \(i \neq j\) of \code{numbers} whose values differ by less than \code{threshold}, \kw{using} \code{get!} and \(|\cdot|\) \\
      \rowcolor{black!12}\textbf{Relation} \\
      {[}\kw{soundness}] \kw{for every element} \code{x} \kw{of} \code{result}, \code{x > 0} and \code{x}~\(\in\)~\code{numbers}. \\
      {[}\kw{coverage}] \kw{for every element} \code{x} \kw{of} \code{numbers}, if \code{x > 0} then \code{x}~\(\in\)~\code{result}. \\
      {[}\kw{multiplicity}] \kw{for every element} \code{x} \kw{of} \code{result}, \code{result.count x = numbers.count x}. \\
      {[}\kw{order}] \kw{for every index} \code{i} \kw{of} \code{result} \kw{and index} \code{j} \kw{of} \code{result}, if \code{i < j} then \code{result[i]!}~\(\le\)~\code{result[j]!}. \\
      {[}\kw{alignment}] \code{result.length = l.length}, and \kw{for every index} \code{i} \kw{of} \code{l}, if \code{i \% 3}~\(\neq\)~\code{0} then \code{result[i]! = l[i]!}. \\
      {[}\kw{case}] \kw{Assuming} \code{strings = []}, \code{result = none}; otherwise \code{result = some s} for the first longest \code{s}. \\
      {[}\kw{recursion}] \kw{Assuming} \code{0 < result}, \code{result - 1 = implementation (string.drop 1)}. \\
      \rowcolor{black!12}\textbf{Boundaries} \\
      {[}\kw{edge}] The guard \code{numbers.length > 1} covers the whole relation, so shorter lists leave \code{result} unconstrained. \\
      {[}\kw{forbidden}] \code{result = numbers.filter (· > 0)}, which would also fix the order. \\
      {[}\kw{ambiguous}] ``Two numbers'' is read as two positions \(i \neq j\), not two distinct values. \\
      \rowcolor{black!12}\textbf{Scaffold} \\
      \kw{Use} \code{numbers.get! i} \kw{for} list access, under \code{i < numbers.length}. \\
      \kw{Avoid} \code{Float} \kw{for} comparing values; the inputs are \code{Rat}. \\
    \end{tabular}
  \end{minipage}}%
  \newlength{\nlfpheight}%
  \setlength{\nlfpheight}{\dimexpr\ht\nlfpexamples+\dp\nlfpexamples\relax}%
  \ifdim\dimexpr\ht\nlfpgrammar+\dp\nlfpgrammar\relax>\nlfpheight\setlength{\nlfpheight}{\dimexpr\ht\nlfpgrammar+\dp\nlfpgrammar\relax}\fi
  \fcolorbox{black!30}{black!4}{\begin{minipage}[t][\nlfpheight][t]{\wd\nlfpgrammar}\usebox{\nlfpgrammar}\end{minipage}}\hfill
  \fcolorbox{black!30}{black!4}{\begin{minipage}[t][\nlfpheight][t]{\wd\nlfpexamples}\usebox{\nlfpexamples}\end{minipage}}
  \caption{The NLFP language. (a) Grammar of plans. (b) Example lines for each module and obligation kind; each fixes a choice that the decoder turns directly into a Lean clause, guard, or operator.}
  \label{fig:nlfp-dsl}
\end{figure}

Informally, we call an NLFP \emph{adequate} for a reference specification if the specification decoded from it accepts and rejects the same testcases as the reference. Learning tries to keep NLFPs as adequate as possible: the auto-encoding path pursues adequacy directly, and the task-generation path carries it over to plans written from requirements.

As illustrated in Figure~\ref{fig:method-training}, each round evaluates two complementary paths:
\begin{enumerate}
    \item \textbf{Auto-Encoding Path (Reconstruction):} We start from the reference specifications to learn which structures must survive a round trip. An encoder prompt \(E_\theta\) maps a Lean formal specification into an NLFP, while a decoder prompt \(D_\phi\) reconstructs it back into Lean: 
    \(z_i = E_\theta(y_i,\sigma_i)\) and \(\hat{y}^{\mathrm{AE}}_i = D_\phi(z_i,\sigma_i)\). Comparing \(\hat{y}^{\mathrm{AE}}_i\) with \(y_i\) provides feedback on formalization choices that may have been lost during reconstruction.
    \item \textbf{Task-Generation Path (Transfer):} A generator prompt \(G_\psi\) maps natural-language task inputs into an NLFP using learned formalization guidance, without receiving \(y_i\) as a forward input. The decoder \(D_\phi\) renders the final specification: \(\hat{z}_i = G_\psi(x_i,\sigma_i)\) and \(\hat{y}^{\mathrm{task}}_i = D_\phi(\hat{z}_i,\sigma_i)\).
\end{enumerate}

\subsection{Iterative Prompt Refinement}

We define the learnable prompt bundle as \(P=(E_\theta,G_\psi,D_\phi)\). Each prompt consists of fixed task instructions followed by reusable formalization instructions that refinement adds, revises, or removes. Algorithm~\ref{alg:prompt-refinement} gives the procedure for \(N\) refinement rounds; our experiments use \(N=5\). Within a round, both paths process every training example with the prompts frozen. At the end of the round, a reflection LLM uses the aggregated failure reports to revise the encoder, generator, and decoder prompts. To diagnose generator errors, the generated plan \(\hat z_i\) is compared with the plan \(z_i\) encoded from the reference specification, which exposes omissions such as a missing guard or count constraint; the generated plan itself is scored through the Lean specification decoded from it.

\begin{algorithm}[t]
  \caption{Reconstruction-guided refinement of the prompt bundle}
  \label{alg:prompt-refinement}
  \small
  \begin{algorithmic}[1]
    \Require Training set \(\mathcal D=\{(x_i,y_i,\sigma_i,c_i,T_i)\}\); initial prompts \(P_0=(E_0,G_0,D_0)\); number of rounds \(N\)
    \For{\(\mathrm{round}=1,\ldots,N\)}
      \Statex \hspace{\algorithmicindent}\emph{// Forward pass with frozen prompts}
      \For{\(i=1,\ldots,|\mathcal D|\)}
        \State \((z_i^{\mathrm{AE}},\hat y_i^{\mathrm{AE}})\gets\mathrm{Reconstruct}(y_i,\sigma_i;P_{\mathrm{round}-1})\)
        \State \((z_i^{\mathrm{task}},\hat y_i^{\mathrm{task}})\gets\mathrm{Formalize}(x_i,\sigma_i;P_{\mathrm{round}-1})\)
      \EndFor
      \Statex \hspace{\algorithmicindent}\emph{// Aggregate feedback before any prompt update}
      \State \(\mathcal E_{\mathrm{round}}\gets\mathrm{Aggregate}\bigl(\{\mathrm{Evaluate}(i,\hat y_i^{\mathrm{AE}},\hat y_i^{\mathrm{task}})\}_{i=1}^{|\mathcal D|}\bigr)\)
      \Statex \hspace{\algorithmicindent}\emph{// Attribute errors and refine each prompt}
      \ForAll{\(S\in\{E,G,D\}\)}
        \State \(S_{\mathrm{round}}\gets\mathrm{Refine}(S_{\mathrm{round}-1},\mathrm{Attribute}(\mathcal E_{\mathrm{round}},S))\)
      \EndFor
    \EndFor
    \State \Return \(P_N=(E_N,G_N,D_N)\)
  \end{algorithmic}
\end{algorithm}

\subsection{Multi-Layer Evaluation and Feedback}

The same signals that guide prompt refinement also define our evaluation protocol. Because strict specification equivalence is difficult to prove routinely, \techname uses three complementary channels as training feedback and as final diagnostic metrics.

\paragraph{LLM Specification Alignment.}
An LLM judge compares a candidate specification against the task, the reference specification, and the behavior of the canonical program. \llmspecalign reports the fraction of held-out problems judged aligned with the intended behavior; it is an absolute alignment score, not a pairwise win rate against the baseline.

\paragraph{Validation Feedback (Python Executable Checks).}
\tdcv uses the canonical program \(c_i\) as a behavioral oracle. An LLM translates the generated Lean \texttt{problem\_spec} into executable Python pre/post-condition checks over testcases \(T_i=\{(u_{ij},v_{ij})\}\). A testcase passes when the precondition is false or the postcondition holds. \compvalrate reports the fraction of passed checks, providing broad but non-certifying feedback on guards, edge cases, and collection behavior.

\begin{figure}[t]
  \centering
  \begin{subfigure}[t]{0.49\linewidth}
    \centering
    \includegraphics[width=\linewidth]{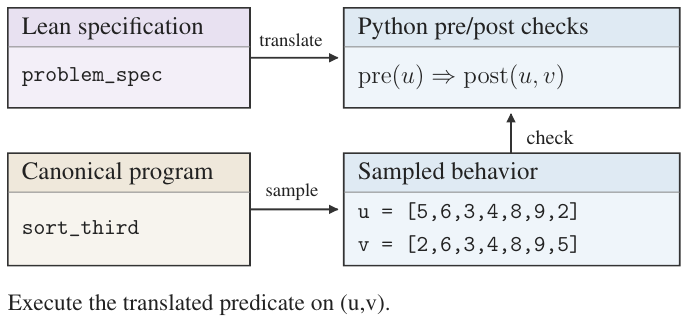}
    \caption{Validation Feedback}
    \label{fig:example-validation-computable}
  \end{subfigure}\hfill
  \begin{subfigure}[t]{0.49\linewidth}
    \centering
    \includegraphics[width=\linewidth]{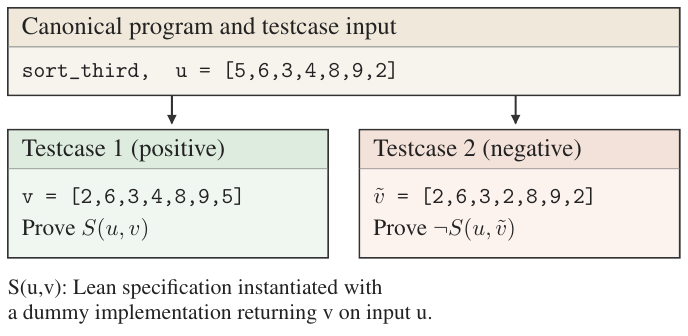}
    \caption{Verification Feedback}
    \label{fig:example-validation-proof}
  \end{subfigure}
  \caption{Two testcase feedback channels on the task of Section~\ref{sec:motivating-example} (CLEVER task 33). The executable channel translates the candidate specification into Python checks; the Lean channel proves acceptance of testcase 1 and rejection of the corrupted output of testcase 2.}
  \label{fig:example-validation}
\end{figure}

\paragraph{Verification Feedback (Lean Proof Obligations).}
\tdpv keeps behavioral checks inside Lean. We construct positive testcases \(T_i^+\), where \(v=c_i(u)\), and negative testcases \(T_i^-\), \rev{where an LLM mutates the output into a wrong \(\tilde{v}\neq c_i(u)\) (Appendix~\ref{app:experimental-environment}).} For each concrete behavior, a dummy implementation returns the testcase output, and Lean attempts to prove that the generated specification accepts the positive behavior or rejects the negative one. \proofvalrate reports the fraction proved successfully (Figure~\ref{fig:example-validation} shows both channels on one task). A failure may reflect proof-search limits rather than an incorrect specification, while a success gives kernel-checked evidence for that concrete input-output pair.

\subsection{Feedback Used for Prompt Refinement}

The round-level report \(\mathcal{E}_{\mathrm{round}}\) aggregates \rev{four signals: Lean compilation errors; semantic disagreement with the task, reference, or canonical-program behavior (alignment); executable pre/post-check failures on testcases (Validation Feedback); and unproved positive or negative Lean obligations (Verification Feedback).} The reflection LLM attributes recurring failures to the relevant prompt and revises its instructions, for example to preserve a helper operator or to use an index rather than a value as a witness. Unproved obligations are treated as diagnostic hints rather than definitive errors. The updated prompts are used in the next round.

\section{Experiments}
\label{sec:experiments}

We organize the evaluation around three research questions:
\begin{itemize}
    \item \textbf{RQ1 (Baseline Comparison):} How does \techname compare with direct generation, generic planning, reranking, and direct feedback refinement on CLEVER?
    \item \textbf{RQ2 (Ablation):} Which components of \techname contribute to specification quality?
    \item \textbf{RQ3 (Generalization):} Does performance carry across model backends, prompt sources, and datasets?
\end{itemize}

\subsection{Experimental Setup}

We evaluate the primary five-fold comparison on CLEVER and cross-dataset transfer on the full 189-task VERINA dataset~\citep{thakur2025clever,ye2505verina}. Each CLEVER instance provides the original natural-language task, formal signatures, a reference Lean \texttt{problem\_spec}, supporting definitions, and a canonical program in Python. VERINA is used for the separate frozen-prompt transfer experiment under RQ3.

On CLEVER, we fit prompts on each fold's training split and evaluate the round-5 bundle on that fold's held-out split, not the best round, although refinement is not monotonic (Figure~\ref{fig:round-python}); all CLEVER results aggregate these held-out results over the 161 tasks. The three primary metrics are \llmspecalign, \compvalrate, and \proofvalrate.

Rates in tables are proportions on $[0,1]$, rounded to two decimal places.

\subsection{Compared Systems}

Our primary baseline is the CLEVER-style few-shot + CoT protocol, which uses the same input as \techname: a requirement and a fixed signature. RQ1 additionally compares generic planning, validation-based reranking, and direct Lean feedback refinement. RQ2 removes components from \techname, including a variant without forward (validation and verification) feedback. Systems that require an implementation or an existing verification target take different inputs; we discuss them in Section~\ref{sec:related-work} instead of comparing against them.

\begin{itemize}
  \item \textbf{Few-shot + CoT:} The model decodes the original natural-language task and formal signatures directly into a Lean formal specification using a few-shot prompt with chain-of-thought reasoning.
  \item \textbf{Free-form Plan-then-Spec:} The model writes an unconstrained natural-language plan before producing the Lean specification.
  \item \textbf{Best-of-5 Validation Reranking:} Five directly generated Lean specifications are ranked using the validation signals, and the highest-ranked candidate is selected.
  \item \textbf{Direct Lean Feedback Refinement:} Validation and verification feedback refine the Lean specification directly, without an NLFP.
  \item \textbf{\techname (Ours):} The model maps the natural-language task to an NLFP using the refined generator prompt, and then decodes the NLFP into a Lean formal specification.
\end{itemize}

\subsection{Results and Analysis}

\paragraph{RQ1: Comparison with baselines.}
Table~\ref{tab:rq1-baselines} reports all methods on the full five-fold CLEVER evaluation. \proofvalrate rises from 58.2\% for few-shot + CoT to 86.6\% for \techname.

\begin{table}[H]
  \centering\small
  \caption{RQ1. Comparison with baselines on CLEVER (161 tasks, five folds).}
  \label{tab:rq1-baselines}
  \setlength{\tabcolsep}{3pt}
  \begin{tabular*}{\linewidth}{@{\extracolsep{\fill}}lccc@{}}
    \toprule
    Method & \twoline{LLM Specification}{Alignment} & \twoline{Validation}{Pass Rate} & \twoline{Verification}{Pass Rate} \\
    \midrule
    Few-shot + CoT & 0.61 & 0.76 & 0.58 \\
    Free-form Plan-then-Spec & 0.65 & 0.85 & 0.76 \\
    Best-of-5 Validation Reranking & 0.60 & 0.83 & 0.50 \\
    Direct Lean Feedback Refinement & 0.54 & 0.85 & 0.80 \\
    \midrule
    \techname & \textbf{0.67} & \textbf{0.91} & \textbf{0.87} \\
    \bottomrule
  \end{tabular*}
\end{table}

\noindent\textbf{Finding for RQ1.} \techname achieves the best result on all three metrics. Free-form planning is the strongest baseline on alignment (0.65), and direct Lean feedback refinement is the strongest on verification (0.80).

\paragraph{RQ2: Component ablation.}
To identify which components contribute to these gains, we ablate the reconstruction auto-encoding path, NLFP prompt refinement, Validation Feedback, and \rev{Verification Feedback, each feedback ablation removing one channel from \(\mathcal{E}_{\mathrm{round}}\).} Table~\ref{tab:rq2-ablation} shows that each component contributes on at least one metric. A complementary ablation removes forward feedback from the NLFP pipeline (Table~\ref{tab:forward-feedback-ablation}).

\begin{table}[H]
  \centering
  \small
  \caption{RQ2. Component ablation on CLEVER.}
  \label{tab:rq2-ablation}
  \setlength{\tabcolsep}{4pt}
    \begin{tabular*}{\linewidth}{@{\extracolsep{\fill}}lccc@{}}
    \toprule
    Method & \twoline{LLM Specification}{Alignment} & \twoline{Validation}{Pass Rate} & \twoline{Verification}{Pass Rate} \\
    \midrule
    Full \techname & \textbf{0.67} & \textbf{0.91} & \textbf{0.87} \\
    \midrule
    w/o reconstruction auto-encoding & 0.47 & 0.89 & 0.85 \\
    w/o NLFP prompt refinement & 0.61 & 0.90 & 0.63 \\
    w/o Validation Feedback & 0.49 & 0.90 & 0.82 \\
    \rev{w/o Verification Feedback} & 0.52 & 0.90 & 0.82 \\
    \bottomrule
  \end{tabular*}
\end{table}

\noindent\textbf{Finding for RQ2.} Removing reconstruction reduces alignment from 0.67 to 0.47, the largest alignment drop in Table~\ref{tab:rq2-ablation}. Removing NLFP prompt refinement reduces the verification pass rate from 0.87 to 0.63, the largest drop on that metric.

\paragraph{RQ3: Generalization.}
\noindent\textbf{Across model backends.}
We evaluate three LLM backends, using the same backend for generation and prompt refinement. \techname improves on few-shot + CoT on all three metrics for each backend (Table~\ref{tab:rq3-cross-llm}).

\begin{table}[H]
  \centering
  \small
  \caption{RQ3. Performance across LLM backends, with prompts refined on the same backend used for inference.}
  \label{tab:rq3-cross-llm}
  \setlength{\tabcolsep}{3pt}
    \begin{tabular*}{\linewidth}{@{\extracolsep{\fill}}llccc@{}}
    \toprule
    Model & Method & \twoline{LLM Specification}{Alignment} & \twoline{Validation}{Pass Rate} & \twoline{Verification}{Pass Rate} \\
    \midrule
    \texttt{gpt-5.4} & Few-shot + CoT & 0.61 & 0.76 & 0.58 \\
    \texttt{gpt-5.4} & \techname & \textbf{0.67} & \textbf{0.91} & \textbf{0.87} \\
    \midrule
    \texttt{deepseek-v3.2} & Few-shot + CoT & 0.24 & 0.78 & 0.67 \\
    \texttt{deepseek-v3.2} & \techname & \textbf{0.42} & \textbf{0.91} & \textbf{0.69} \\
    \midrule
    \texttt{gemini-3.1-pro-preview} & Few-shot + CoT & 0.88 & 0.89 & 0.79 \\
    \texttt{gemini-3.1-pro-preview} & \techname & \textbf{0.90} & \textbf{0.92} & \textbf{0.82} \\
    \bottomrule
  \end{tabular*}
\end{table}

\noindent\textbf{Across prompt sources.}
This experiment holds the inference backend fixed at \texttt{deepseek-v3.2} and varies only which backend refined the \techname prompts; the few-shot + CoT row is a reference. Table~\ref{tab:prompt-source-transfer} shows that prompts refined with \texttt{gpt-5.4} raise alignment from 0.42 to 0.58 and verification from 0.69 to 0.78 relative to prompts refined with \texttt{deepseek-v3.2} itself, while validation stays at 0.91. Only prompt text is transferred; no model parameters are shared.

\begin{table}[H]
  \centering\small
  \caption{RQ3. Prompt-source transfer on CLEVER; \texttt{deepseek-v3.2} is the inference backend in every row.}
  \label{tab:prompt-source-transfer}
  \setlength{\tabcolsep}{3pt}
  \begin{tabular*}{\linewidth}{@{\extracolsep{\fill}}lccc@{}}
    \toprule
    Configuration & \twoline{LLM Specification}{Alignment} & \twoline{Validation}{Pass Rate} & \twoline{Verification}{Pass Rate} \\
    \midrule
    Few-shot + CoT & 0.24 & 0.78 & 0.67 \\
    \techname: \texttt{deepseek-v3.2}-refined & 0.42 & \textbf{0.91} & 0.69 \\
    \techname: \texttt{gpt-5.4}-refined & \textbf{0.58} & \textbf{0.91} & \textbf{0.78} \\
    \bottomrule
  \end{tabular*}
\end{table}

\noindent\textbf{Across datasets.}
This experiment holds the CLEVER-trained prompt bundle fixed and changes the evaluation dataset to all 189 VERINA tasks~\citep{ye2505verina}. No VERINA reference specification or validation feedback is used for prompt refinement. With \texttt{gpt-5.4} as the inference backend for both methods, Table~\ref{tab:dataset-transfer} shows improvements on all three metrics. This result applies only to the task interface studied here; stateful and multi-function specifications are outside the evaluated setting.

\begin{table}[H]
  \centering\small
  \caption{RQ3. Frozen-prompt transfer from CLEVER to the full VERINA dataset (189 tasks).}
  \label{tab:dataset-transfer}
  \setlength{\tabcolsep}{3pt}
  \begin{tabular*}{\linewidth}{@{\extracolsep{\fill}}lccc@{}}
    \toprule
    Method & \twoline{LLM Specification}{Alignment} & \twoline{Validation}{Pass Rate} & \twoline{Verification}{Pass Rate} \\
    \midrule
    Few-shot + CoT & 0.56 & 0.61 & 0.83 \\
    CLEVER-trained \techname & \textbf{0.89} & \textbf{0.74} & \textbf{0.94} \\
    \bottomrule
  \end{tabular*}
\end{table}

\section{Discussion}
\label{sec:discussion}

\paragraph{Feedback channels and evaluator reliability.}
The two feedback channels can disagree. In the string XOR example, the Python translation passes the sampled checks, but the Lean obligations fail because the specification indexes a string with the wrong type (Appendix~\ref{app:proof-obligation-success}). Lean cannot establish that an LLM faithfully translated the requirement, so we also check cross-channel consistency and audit evaluator artifacts (Appendix~\ref{app:evaluator-diagnostics}). \techname has the highest full-consistency rate, the fraction of testcases on which both channels agree with the expected result: 0.74, against 0.70 for direct Lean feedback and 0.45 for few-shot + CoT.

\paragraph{Ambiguity in requirements.}
Some requirements admit several reasonable formalizations: ``are any two numbers closer to each other than given threshold'' (CLEVER task~0) does not say whether two numbers means two positions or two distinct values. Because the reference specification settles such choices, supervision follows the benchmark's reading, and a defensible alternative reading is scored as a failure. Refinement can then absorb benchmark conventions (e.g., ``keep \texttt{get!}'') into the learned intermediate representation alongside reading-independent knowledge such as pairing sortedness with a permutation constraint (Section~\ref{sec:motivating-example}), and such conventions transfer only to datasets that share them. We therefore see ambiguity as something to resolve interactively rather than to learn away. The \texttt{[ambiguous]} note of an NLFP marks where a reading is chosen; an interactive extension could decode one specification per candidate reading, find testcases on which they disagree, and ask the requester which output is intended, for example whether \texttt{[1.0, 1.0]} with threshold \texttt{0.5} should return \texttt{true}. The answer fixes the reading for the task at hand and also provides supervision that separates conventions from knowledge in the learned prompts.

\paragraph{Limitations.}
Our evaluation covers single-function input-output specifications on CLEVER and VERINA, not multi-function APIs, mutable state, concurrency, or temporal properties. Behavioral feedback relies on a canonical program, and Lean checks only the constructed obligations, which may miss intended semantics or boundary cases. Finally, refinement accumulates all learned instructions for a role in a single prompt without a length budget, and the generator prompt is still growing at round~5 (Figure~\ref{fig:prompt-length}); with many more training tasks, the learned NLFP instructions may become long. Future work could split them into separable instruction sets (e.g., collection semantics or guard scope) loaded only when relevant.

\section{Related Work}
\label{sec:related-work}

\paragraph{Natural-language formalization.}
Lang2LTL grounds natural-language commands in temporal logic, while nl2spec links temporal subformulas to source phrases for interactive correction~\citep{liu2023lang2ltl,cosler2023nl2spec}. Our target is a typed, function-level Lean \texttt{problem\_spec}, whose guard scope, witness choice, and collection semantics NLFPs record before Lean decoding.

\paragraph{Program specifications from language and code.}
nl2postcond generates method postconditions from natural language, and NL2Contract also infers preconditions~\citep{endres2024postconditions,richter2025contracts}. WebTestPilot infers symbolic pre- and postconditions as executable web test oracles~\citep{teoh2026webtestpilot}. AutoSpec uses static analysis and verification feedback, while SpecGen uses program comprehension, specification mutation, and verifiability-based selection~\citep{wen2024autospec,ma2025specgen}. Like the other methods in RQ1, \techname takes only a requirement and fixed Lean signature.

\paragraph{Intermediate reasoning and feedback.}
Draft, Sketch, and Prove guides proof search with informal sketches, and AlphaVerus and Baldur improve proof-oriented artifacts~\citep{jiang2023draft,aggarwal2024alphaverus,first2023baldur}. Grape learns embeddings that preserve grammar-rule structure and content~\citep{zhu2022grape}. NLFPs record specification choices in a fixed textual grammar, and testcase feedback refines the reusable instructions for writing and decoding them.

\section{Conclusion}

We introduced \techname for \tasknameemph from natural-language requirements and fixed Lean signatures. Its NLFPs, learned by reconstruction, make guard, witness, and collection choices explicit before Lean decoding, and prompt refinement with semantic, executable, and Lean feedback raises the verification pass rate on CLEVER from 58.2\% to 86.6\%. An NLFP can state an interpretation that the requirement leaves open, but the requester may still need to confirm it.


\clearpage
\renewcommand{\acksection}{\section*{Acknowledgments}}
\begin{ack}

This research is supported in part by the National Key Research and Development Program of China (Advanced Computing and Emerging Software, Grant No. 2025YFB4507200), the National Natural Science Foundation of China (62572300), the Ministry of Education, Singapore (MOE-T2EP20124-0017, MOET32020-0004), the National Research Foundation, Singapore and the Cyber Security Agency under its National Cybersecurity R\&D Programme (NCRP25-P04-TAICeN), DSO National Laboratories under the AI Singapore Programme (AISG Award No: AISG2-GC-2023-008-1B), and Cyber Security Agency of Singapore under its National Cybersecurity R\&D Programme and CyberSG R\&D Cyber Research Programme Office, and partially by HUAWEI's AI Hundred Schools Program using the Ascend AI technology stack. Any opinions, findings and conclusions or recommendations expressed in this material are those of the author(s) and do not reflect the views of National Research Foundation, Singapore, Cyber Security Agency of Singapore as well as CyberSG R\&D Programme Office, Singapore.
We are also grateful to Prof.~Zhenjiang Hu from Peking University for his insightful suggestions on this work.
\end{ack}

\bibliographystyle{unsrtnat}
\bibliography{main}

\clearpage

\appendix

\section{Additional NLFP Learning Examples}
\label{app:nlfp-learned-examples}

Complementing Figure~\ref{fig:nlfp-dsl}, this section gives qualitative examples of how NLFPs turn underspecified requirements into explicit formalization decisions before decoding.

\paragraph{What NLFPs capture.}
An NLFP fixes formalization decisions that natural-language requirements often leave implicit and that are hard to correct once a model has committed to a Lean specification. NLFPs tie the task to concrete Lean types and helpers, state collection behavior that separates under-constrained specifications from precise ones, and fix the shape of propositions through guard placement, witness choice, and local definitions. Prompt refinement also teaches NLFPs Lean-specific conventions, such as tuple destructuring and index-variable naming.

\paragraph{Types and helpers.}
NLFPs tie the task to the Lean types and helper functions used by the benchmark. Figure~\ref{fig:nlfp-type-example} shows a string-processing task in which the NLFP records that the input is a \texttt{String}, the output is a \texttt{List Nat}, and the result is aligned with the list of space-separated groups. Beyond paraphrasing the task, the plan commits to equal list lengths, per-index access, and a helper anchor (\texttt{count\_max\_paren\_depth}). These are the choices the decoder must preserve: tokenization, result shape, index alignment, and helper semantics.

\begin{figure}[bp]
  \centering
  \begin{minipage}{0.94\linewidth}
  \scriptsize
\textbf{NLFP.}
\begin{Verbatim}[breaklines=true,frame=single,framesep=2mm]
Signature:
  Input paren_string : String
  Result result : List Nat - one depth per group, in left-to-right order
Definitions:
  Define groups as the groups of paren_string split on the literal space,
    using split
Relation:
  [alignment] result.length = groups.length, and for every index i of result,
    if groups[i]! is balanced then count_max_paren_depth groups[i]! = result[i]!.
Boundaries:
  [forbidden] any tokenization other than the literal-space split.
Scaffold:
  Use paren_string.split (fun x => x = ' ') for groups
  Use count_max_paren_depth for the nesting depth of a group
\end{Verbatim}
\textbf{Reference Lean anchor.}
\begin{Verbatim}[breaklines=true,frame=single,framesep=2mm]
let paren_space_split := paren_string.split (fun x => x = ' ');
result.length = paren_space_split.length /\
forall i, i < result.length ->
  let group := paren_space_split[i]!;
balanced_paren_non_computable group '(' ')' ->
  count_max_paren_depth group = result[i]!
\end{Verbatim}
  \end{minipage}
  \caption{An NLFP recording type and helper choices: \texttt{String} tokenization, \texttt{List Nat} output, index alignment, and Lean helper predicates. The plan is the logged one, written in the grammar of Figure~\ref{fig:nlfp-dsl}.}
  \label{fig:nlfp-type-example}
\end{figure}

\paragraph{Collection semantics.}
The requirement ``Return only positive numbers'' leaves open whether to preserve duplicates or order. Figure~\ref{fig:nlfp-collection-example} shows the choice made by the CLEVER reference relation: the output contains only positive input values, includes every positive input value, and preserves its count. The specification does not constrain the order of the result.

\begin{figure}
  \centering
  \begin{minipage}{0.94\linewidth}
  \scriptsize
\textbf{NLFP.}
\begin{Verbatim}[breaklines=true,frame=single,framesep=2mm]
Signature:
  Input numbers : List Int
  Result result : List Int
Relation:
  [soundness] for every element x of result, x > 0 and x ∈ numbers.
  [coverage] for every element x of numbers, if x > 0 then x ∈ result.
  [multiplicity] for every element x of result, result.count x = numbers.count x.
Boundaries:
  [ambiguous] "positive" is read as strictly greater than 0.
  [forbidden] set membership in place of count equality.
\end{Verbatim}
\textbf{Decoded Lean.}
\begin{Verbatim}[breaklines=true,frame=single,framesep=2mm]
let spec (result : List Int) :=
  result.all (fun x => x > 0 /\ x ∈ numbers) /\
  numbers.all (fun x => x > 0 -> x ∈ result) /\
  result.all (fun x => result.count x = numbers.count x);
exists result, implementation numbers = result /\ spec result
\end{Verbatim}
  \end{minipage}
  \caption{A list-output NLFP states the positivity, membership, and multiplicity decisions before Lean decoding; each \emph{Relation} obligation becomes one conjunct of the decoded specification. The plan is the logged one, written in the grammar of Figure~\ref{fig:nlfp-dsl}.}
  \label{fig:nlfp-collection-example}
\end{figure}

\paragraph{Guard and witness scope.}
Tasks with Boolean results and existential witnesses benefit from explicit planning. For a task that checks for ``close elements,'' the training NLFP states that the Boolean result depends on two distinct \emph{indices} (not just two values) and that the relation is guarded by \texttt{numbers.length > 1}. The decoded Lean keeps both the index witnesses and the guarded Boolean branch:
\begin{center}
\begin{minipage}{0.94\linewidth}
\scriptsize
\textbf{NLFP.}
\begin{Verbatim}[breaklines=true,frame=single,framesep=2mm]
Signature:
  Input numbers : List Rat
  Input threshold : Rat
  Result res : Bool
Definitions:
  Define close as two positions i ≠ j of numbers whose values differ by less than
    threshold, using get! and |·|
Relation:
  [case] Assuming numbers.length > 1, res is true exactly when close holds.
Boundaries:
  [edge] the guard numbers.length > 1 covers the whole relation, so shorter lists
    leave res unconstrained.
  [ambiguous] "two numbers" is read as two positions i ≠ j, not two distinct values.
\end{Verbatim}
\textbf{Decoded Lean.}
\begin{Verbatim}[breaklines=true,frame=single,framesep=2mm]
let spec (res : Bool) :=
  numbers.length > 1 ->
    if res then numbers_within_threshold else not numbers_within_threshold
\end{Verbatim}
\end{minipage}
\end{center}
The phrase ``any two numbers closer than the threshold'' does not say whether the witnesses are values or positions, whether duplicate values count, or where the length guard applies; the plan makes each of these explicit.

\paragraph{Lean syntax and local definitions.}
Prompt-refinement logs show that NLFPs also acquire Lean surface conventions that affect compilation. One feedback item instructed the encoder to record tuple destructuring as \texttt{let (smaller, larger) := result} and to write a universal closest-pair clause as chained implications, because the decoder otherwise rewrote them as projections and conjoined premises. Another feedback item caught an index-variable error in a recursive sum relation: the decoded tail condition incorrectly used \texttt{-99 <= arr[i]!} instead of the required \texttt{-99 <= arr[i']!}. Using \texttt{i} instead of \texttt{i'} changes which array element the tail condition constrains.

\section{Positive and Negative Testcases}
\label{app:testcase-behavior}

Positive testcases check whether a specification accepts expected outputs. Negative testcases check whether it rejects corrupted outputs. A specification can reject an expected output for one input and accept a corrupted output for another.

For the positive-list task, the Python checks accept \texttt{[-2, 3, 0, 3, -1, 1] -> [3, 3, 1]}, in which \texttt{3} occurs twice, as in the input. Verification checks fewer behaviors, and a failed obligation can reflect proof-search difficulty rather than an incorrect specification. A successful obligation, however, gives kernel-checked evidence that the generated specification accepts that input-output pair or rejects a corrupted one.

The nested-parentheses task shows why testcase-level feedback is useful. The generated specification handles regular nonempty inputs, accepting examples such as \texttt{"() ((())) ()" -> [1,3,1]}, where each group is mapped to its maximum nesting depth. The positive boundary case \texttt{"" -> []} then isolates the remaining issue: how the empty string is tokenized and how the benchmark's guarded helper behaves on it. Unlike a generic failure signal, this points to the specific choice that needs refinement. Negative cases test the opposite direction: corrupted outputs, such as replacing \texttt{[1,3,1]} with a list of wrong depths, should be rejected, and Lean proves 9 of the 10 negative obligations for this task. Together, positive and negative testcases show whether a specification accepts the expected outputs and rejects the corrupted ones.

\section{Testcase Proof vs. Full Specification Equivalence}
\label{app:testcase-proof}

Proving that two full specifications are equivalent is much harder than checking concrete testcase behavior. Full equivalence requires showing that two predicates agree on all inputs and outputs, often over infinite domains and user-defined helper functions. Such proofs typically need induction, extensionality, auxiliary lemmas, arithmetic facts, and careful unfolding of local definitions, and current automated provers cannot discharge them reliably across a heterogeneous benchmark such as CLEVER.

\tdpv instead narrows the proof target to one concrete input-output pair at a time. We substitute a dummy implementation that returns a fixed output, so the resulting theorem asks whether the generated specification accepts an expected output or rejects a corrupted one. Many such obligations reduce to decidable equalities, finite list membership or count facts, Boolean conditions, or ground arithmetic, which makes them far easier to prove. When an obligation succeeds, Lean's kernel has checked the proof. The result is evidence for that specific pair, conditional on the testcase and obligation faithfully representing the intended behavior; it does not establish equivalence of the full specifications.

\section{When Testcase Proof Obligations Succeed or Fail}
\label{app:proof-obligation-success}

In our proof artifacts, obligations usually succeed when the fixed testcase reduces the specification to decidable list operations, arithmetic checks, or Boolean evaluation. In the \texttt{List Int} filter task, for example, once the dummy implementation fixes the input and output lists, the obligation reduces to simple equalities or membership and count facts over finite lists.

Obligations usually fail when the proof would need to repair a representation mismatch, supply a missing helper lemma, or elaborate a specification that is not type-correct. In the string XOR case (Figure~\ref{fig:proof-string-index-example}), verification traces the failure to how Lean represents string positions, not to a mathematical obstacle.

The same case shows why validation and verification are not interchangeable. The Python checks pass on all sampled testcases, while verification proves none, because the generated Lean indexes strings with \texttt{String.get! i} using a \texttt{Nat} index; Lean requires a \texttt{String.Pos} instead. A specification can therefore pass the Python checks while still being ill-typed in Lean.

Comparing the two channels also helps detect false positives. The LLM-translated Python checks provide scalable feedback, but an overly charitable translation can inflate its pass rate. Lean checks each constructed proposition, yet an incorrect obligation or testcase polarity can still misrepresent the intended evaluation. Cross-channel consistency and manual auditing therefore complement kernel checking (Appendix~\ref{app:evaluator-diagnostics}). A higher \proofvalrate indicates that more sampled obligations were discharged; it does not by itself establish that the natural-language requirement was formalized correctly.

\begin{figure}
  \centering
  \begin{minipage}{0.94\linewidth}
  \scriptsize
\textbf{NLFP.}
\begin{Verbatim}[breaklines=true,frame=single,framesep=2mm]
Signature:
  Input a : String
  Input b : String
  Result result : String
Definitions:
  Define xor_bit i as '1' if a[i] and b[i] differ and '0' if they are equal
Relation:
  [alignment] result.length = a.length, and for every index i of a,
    result[i] = xor_bit i.
\end{Verbatim}
\textbf{Lean issue exposed by verification.}
\begin{Verbatim}[breaklines=true,frame=single,framesep=2mm]
generated: forall i, i < a.length ->
  ((result.get! i = '1') <-> (a.get! i != b.get! i))

Lean-compatible pattern: let i_pos := String.Pos.mk i;
  (a.get i_pos = b.get i_pos -> result.get i_pos = '0') /\
  (a.get i_pos != b.get i_pos -> result.get i_pos = '1')
\end{Verbatim}
  \end{minipage}
  \caption{Verification exposes a Lean-specific type error that the Python checks do not detect: the plan has no \emph{Scaffold} hint for how string positions are indexed, and the decoder uses a \texttt{Nat} index where Lean requires \texttt{String.Pos}.}
  \label{fig:proof-string-index-example}
\end{figure}

\section{Additional Experimental Analysis}
\label{app:additional-experimental-analysis}

\paragraph{Main comparison.}
In the primary \texttt{gpt-5.4} setting, \techname improves \llmspecalign from 60.6\% to 66.7\%, \compvalrate from 76.2\% to 91.4\%, and \proofvalrate from 58.2\% to 86.6\%.

\paragraph{Ablation interpretation.}
Removing Validation Feedback or \rev{Verification Feedback} has a small effect on the validation pass rate (0.91 to 0.90) but lowers the verification pass rate from 0.87 to 0.82 and alignment from 0.67 to 0.49 and 0.52, respectively.

\begin{revblock}
The validation pass rate is close to saturation and counts a testcase as passed whenever the translated precondition is false, so it may be less sensitive than alignment to semantic regressions. Some ablated variants fall below few-shot + CoT (alignment 0.47 without reconstruction, 0.49 without Validation Feedback, and 0.52 without Verification Feedback; verification 0.43 without forward feedback). Since NLFPs without prompt refinement match the baseline on alignment (0.61), one possible reading is that refinement driven by incomplete feedback adds shared instructions that can hurt many tasks at once. On VERINA, the larger alignment gain and the reversed order of validation and verification for both methods may reflect differences in task descriptions, specification style, and testcases between the two datasets; we therefore compare methods within each dataset rather than absolute rates across datasets.
\end{revblock}

\paragraph{Cross-model behavior.}
The framework improves over few-shot + CoT across all evaluated backends, but the dominant gain differs by model. \texttt{deepseek-v3.2} benefits most in \llmspecalign, rising from 24.2\% to 42.4\%, whereas \texttt{gpt-5.4} benefits most in \proofvalrate, rising from 58.2\% to 86.6\%. \texttt{gemini-3.1-pro-preview} starts from a stronger few-shot + CoT baseline and achieves the highest absolute \llmspecalign and \compvalrate.

\paragraph{Statistical reporting.}
The main comparison, component ablations, and cross-backend rates are aggregate held-out rates over the 161-instance CLEVER benchmark under five disjoint folds, so each instance contributes once per compared system. \rev{A paired test on per-task \proofvalrate over the 161 tasks gives \(p=5.3\times10^{-4}\) against few-shot + CoT, \(p=1.7\times10^{-18}\) against Best-of-5 Validation Reranking, and \(p=0.035\) against Direct Lean Feedback Refinement. Other comparisons are reported as aggregate rates without significance tests.}

\paragraph{Prompt-refinement dynamics.}
In the separate \texttt{gpt-5.4} round diagnostic, the validation (Python) pass rate is 86.7\% in round 1, peaks at 90.5\% in round 2, and ends at 86.4\% in round 5. The 91.4\% result reported in the main comparison comes from the held-out five-fold evaluation of the round-5 bundles.

\begin{figure}[t]
  \centering
  \begin{subfigure}[t]{0.49\linewidth}
    \centering
    \includegraphics[width=\linewidth]{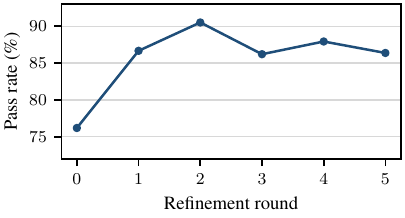}
    \caption{Validation (Python) pass rate}
    \label{fig:round-python-pass}
  \end{subfigure}
  \hfill
  \begin{subfigure}[t]{0.49\linewidth}
    \centering
    \includegraphics[width=\linewidth]{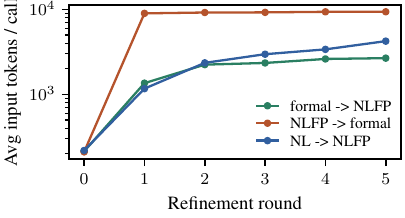}
    \caption{Input tokens per call}
    \label{fig:round-prompt-length}
  \end{subfigure}
  \caption{Separate \texttt{gpt-5.4} refinement diagnostic. The round-0 pass rate is the few-shot baseline, and the round-0 token counts are estimates for the initial prompts.}
  \label{fig:round-python}
  \label{fig:prompt-length}
\end{figure}

\paragraph{Prompt-length behavior.}
The token plot uses rough estimates for the initial prompt text at round~0. For rounds~1--5, it shows input tokens per API call averaged over the calls for each stage. These totals include task context.

\begin{table}
  \centering
  \small
  \caption{\texttt{gpt-5.4} API cost for a 161-task training run and forward evaluation, computed from usage logs at the default price tier.}
  \label{tab:rq1-token-runtime}
  \setlength{\tabcolsep}{5pt}
  \begin{tabular}{lccc}
    \toprule
    Stage & Scope & API cost & Cost/problem \\
    \midrule
    Training \techname & one 161-problem run & \$58.28 & \$0.362 \\
    Forward evaluation, few-shot + CoT & 161 problems & \$0.46 & \$0.003 \\
    Forward evaluation, \techname & 161 problems & \$1.20 & \$0.007 \\
    \bottomrule
  \end{tabular}
\end{table}

\section{Supplementary Controls, Transfer, and Reliability Diagnostics}
\label{app:supplementary-protocol}

\paragraph{Reporting scope.}
All CLEVER comparisons, including the additional baselines and the forward-feedback ablation, cover the 161 CLEVER tasks under five-fold cross-validation. All methods use the same tasks, testcase artifacts, and Lean environment, and, except in the cross-backend comparison, the \texttt{gpt-5.4} backend.

\begin{table}[H]
  \centering\small
  \caption{RQ2. Effect of removing forward feedback on CLEVER.}
  \label{tab:forward-feedback-ablation}
  \setlength{\tabcolsep}{4pt}
  \begin{tabular*}{\linewidth}{@{\extracolsep{\fill}}lccc@{}}
    \toprule
    Method & \twoline{LLM Specification}{Alignment} & \twoline{Validation}{Pass Rate} & \twoline{Verification}{Pass Rate} \\
    \midrule
    Full \techname & \textbf{0.67} & \textbf{0.91} & \textbf{0.87} \\
    Without forward feedback & 0.52 & 0.78 & 0.43 \\
    \bottomrule
  \end{tabular*}
\end{table}

The forward-feedback ablation retains reconstruction-guided NLFP planning but removes downstream validation and verification refinement. This ablation differs from the \emph{w/o Validation Feedback} \rev{and \emph{w/o Verification Feedback} variants in Table~\ref{tab:rq2-ablation}, each of which removes only one of the two channels.}

For VERINA, both methods receive the natural-language task and fixed Lean signature. They use the same inference backend (\texttt{gpt-5.4}), tasks, and evaluators. The \techname prompts are frozen after CLEVER training.

\subsection{Conventional Specification-Synthesis Metrics}
\label{app:conventional-metrics}

\begin{table}[t]
  \centering\small
  \caption{Supplementary conventional metrics. Proved Negative Rejection counts corrupted outputs that Lean proves the specification rejects; failure to prove rejection is not evidence of acceptance.}
  \label{tab:conventional-metrics}
  \begin{tabular*}{\linewidth}{@{\extracolsep{\fill}}lrr@{}}
    \toprule
    Metric & Few-shot + CoT & \techname \\
    \midrule
    Initial Type-Check & 0.61 & 0.61 \\
    Repaired Type-Check & 0.94 & 0.97 \\
    Positive Acceptance & 0.76 & 0.85 \\
    Proved Negative Rejection & 0.16 & 0.53 \\
    Exact Match & 0.00 & 0.00 \\
    \bottomrule
  \end{tabular*}
\end{table}

Type checking measures formal validity, while positive acceptance and negative rejection characterize behavioral discrimination: an under-constrained specification may accept both expected and corrupted outputs. The initial type-check rate is unchanged, but repaired validity and both behavioral diagnostics improve (Table~\ref{tab:conventional-metrics}). Exact match remains zero for both systems and is only a surface diagnostic because equivalent Lean relations may have different syntax. We report these as separate diagnostics and do not aggregate them into the primary Verification Pass Rate.

\subsection{Cross-Channel Consistency and Artifact Audit}
\label{app:evaluator-diagnostics}
Full consistency is evaluated per sampled testcase in the CLEVER diagnostic (Section~\ref{sec:discussion}). Its conjunctive criterion requires the Python checks to return the expected result, the corresponding Lean obligation to compile, and Lean to prove the expected positive or negative proposition. The conjunctive criterion prevents either channel alone from determining success, although shared settings and cross-channel agreement cannot rule out correlated errors.

We audited 16 successful artifacts from 16 distinct CLEVER tasks. All 16 faithfully represented the candidate in Python and in the Lean obligation and used the correct testcase polarity. Fifteen candidates matched the task; one failed on an untested boundary case.

\subsection{Task-Level Failure Analysis}
\label{app:failure-analysis}

\begin{table}[H]
  \centering\small
  \caption{Primary failure mechanisms considered in the CLEVER analysis.}
  \label{tab:failure-taxonomy}
  \setlength{\tabcolsep}{12pt}
  \renewcommand{\arraystretch}{1.08}
  \begin{tabular}{@{}lp{0.52\linewidth}@{}}
    \toprule
    Primary failure type & Typical manifestation \\
    \midrule
    Incorrect guard or precondition scope & A misplaced implication makes the specification vacuously true. \\
    Under-constrained specification & The output is not tied closely enough to the input. \\
    Collection, multiplicity, or ordering mismatch & The relation loses counts or ordering requirements. \\
    Over-constrained specification & Expected outputs are rejected. \\
    Lean-specific type or helper mismatch & The proposed relation cannot elaborate as intended. \\
    Other boundary cases & Edge behavior is formalized incorrectly. \\
    \bottomrule
  \end{tabular}
\end{table}

Table~\ref{tab:failure-taxonomy} organizes the error mechanisms illustrated by failed specifications. Guard-scope errors include parsing conditions placed inside an existentially quantified implication, which makes it vacuously true. Under-constraint includes replacing the input-to-parsed-value relation with \texttt{True}, disconnecting the result from the input. Other cases mishandle empty delimiter fragments, introduce fold-initialization values absent from the input, or strengthen approximate numerical requirements to exact equality. These observations motivate explicit NLFP instructions for scope, input-output dependencies, collection semantics, and boundary cases.

\section{Additional Related Work}
\label{app:additional-related-work}

\paragraph{From semantic parsing to specification inference.}
Semantic parsing maps natural-language sentences to logical forms \citep{zettlemoyer2005learning}. Daikon infers likely invariants from execution traces \citep{ernst2001dynamically}, while Houdini filters candidate annotations using feedback from the ESC/Java verifier \citep{flanagan2001houdini}. MINES proposes invariants from API signatures and database schemas and filters them using execution logs~\citep{zhang2026mines}. \techname starts from natural-language task descriptions and fixed Lean signatures, and uses reconstruction to learn intermediate formalization plans.

\paragraph{Temporal-logic roots.}
Temporal logics such as LTL and branching-time logic are standard specification languages for reactive and concurrent systems \citep{pnueli1977temporal,clarke1982skeletons}, and much natural-language-to-specification work targets them~\citep{english2025grammar,quansah2026verify,english2025verifiable}. Temporal formulas, however, describe traces and state transitions, whereas CLEVER-style Lean \texttt{problem\_spec} synthesis requires typed, function-level input-output relations. In this setting, collection semantics, local helper definitions, witness binders, and Lean representation choices become the main difficulties.

\paragraph{Recent specification-generation systems.}
Recent work spans different input interfaces and targets~\citep{li2026osvbench,bursuc2025benchmark,cao2025informal,tu2025agentic,sevenhuijsen2025vecogen}. nl2postcond maps natural-language intent to program assertions, while NL2Contract extends this line to preconditions and postconditions~\citep{endres2024postconditions,richter2025contracts}; these are the closest requirement-centered tasks. AutoSpec and SpecGen instead incorporate program analysis or implementation context, while FormalBench and VeriAct study other specification and verification settings~\citep{wen2024autospec,ma2025specgen,le2025can,misu2026veriact}. \techname targets Lean \texttt{problem\_spec} relations from a requirement and fixed signature. At inference time, its generator sees neither canonical programs nor reference specifications; because target languages and evaluation pipelines differ, we do not compare numerically with those systems.

\paragraph{Baseline scope.}
We use a CLEVER-style few-shot + CoT protocol as the primary baseline because it is a reproducible baseline with the same interface: a natural-language task and fixed Lean signature in, a Lean \texttt{problem\_spec} out. Search-based prompting strategies are variants~\citep[see also][]{singhvi2023dspy,kim2026don,sun2026prompt} rather than established systems for Lean specification synthesis, and they would still need task-specific validators and selection criteria. Proof-oriented systems such as COPRA, AlphaVerus, and Baldur~\citep{thakur2023context,aggarwal2024alphaverus,first2023baldur} address a complementary problem: they synthesize or repair proofs and programs once a specification or verification condition is given~\citep[see also][]{szegedy2020autoformalization,zheng2022minif2f,azerbayev2023llemma,wu2024internlm2,ruida2025ma,baba2025prover}. Refine4LLM likewise uses a formal specification to guide program refinement and generate proof obligations~\citep{cai2025automated}. Comparing against these systems would change the input contract rather than isolate the contribution of NLFP-based specification generation. We instead include free-form planning, Best-of-5 validation reranking, and direct Lean feedback refinement as baselines (Table~\ref{tab:rq1-baselines}), and treat NLFPs without forward feedback as an ablation of \techname (Table~\ref{tab:forward-feedback-ablation}).

\paragraph{Candidate ranking and compilation repair.}
Condor ranks generated programs using learned representations that capture fine-grained code differences~\citep{liang2025condor}. Our Best-of-5 baseline ranks candidate Lean specifications by their agreement with testcases. OrdinalFix searches for edits that repair compilation errors~\citep{zhang2023ordinalfix}; in our setting, a specification can compile while still omitting a required behavioral constraint.

\section{Experimental Environment}
\label{app:experimental-environment}

We ran the evaluation pipeline on a 48-core x86-64 cloud server with 96\,GB of memory. All large language model invocations were routed through official remote APIs; no local LLMs were served or fine-tuned during this study.

The evaluation runner uses up to 64 parallel workers for model calls and validation jobs. We used three model backends: \texttt{gpt-5.4-2026-03-05}, \texttt{deepseek-v3.2}, and \texttt{gemini-3.1-pro-preview}.

\begin{revblock}
\paragraph{Evaluator models.} The backend listed in each table is the target model: it runs the encoder, generator, and decoder prompts and the reflection step that refines them. All evaluation components are held fixed at \texttt{gpt-5.4-2026-03-05} in every experiment, including the cross-backend and prompt-source comparisons (Tables~\ref{tab:rq3-cross-llm} and~\ref{tab:prompt-source-transfer}): the \llmspecalign judge, the LLM that translates a Lean \texttt{problem\_spec} into Python pre/post-condition checks, and the LLM that writes proofs for the Lean testcase obligations. Changing the backend therefore changes only the system under test, not the evaluator.

\paragraph{Hyperparameters.} We do not set a sampling temperature; every call uses the provider's default. Lean compilation errors are returned to the decoder for at most five repair rounds. The few-shot + CoT baseline uses two in-context examples. Prompt refinement runs for at most \(N=5\) rounds, and we evaluate the round-5 bundle.

\paragraph{Testcases.} TestGeneralizer expands scenario coverage by generalizing developer-written tests~\citep{qi2026generalizing}. In our evaluation, CLEVER supplies a canonical program in Python for each task, which we use to obtain expected outputs. For each task, an LLM proposes valid inputs that cover normal and boundary cases (e.g., empty, singleton, duplicate, tie, and threshold inputs), and the canonical program computes the expected output of each, giving the positive testcases. Each negative testcase keeps the input of a positive testcase and replaces its output with a plausible but wrong one obtained by LLM mutation; the LLM chooses the mutation (for example a flipped Boolean, an off-by-one value, a missing or extra element, a reordering, or a string edit), and we discard any mutant equal to the expected output. Held-out evaluation uses 30 positive and 30 negative testcases per task. Prompt refinement uses a separate, smaller set of 5 positive and 5 negative testcases per training task.
\end{revblock}
The Python and Lean checks are defined in Section~\ref{sec:method}.

\clearpage

\section*{NeurIPS Paper Checklist}

\begin{enumerate}

\item {\bf Claims}
    \item[] Question: Do the main claims made in the abstract and introduction accurately reflect the paper's contributions and scope?
    \item[] Answer: \answerYes{}.
    \item[] Justification: The abstract and introduction state the contributions: NLFP-based \taskname with reconstruction-guided prompt refinement, a multi-layer evaluation protocol, and an empirical evaluation on CLEVER and VERINA. The introduction separates the general task from the CLEVER benchmark, and the Limitations paragraph states the restricted scope.

\item {\bf Limitations}
    \item[] Question: Does the paper discuss the limitations of the work performed by the authors?
    \item[] Answer: \answerYes{}.
    \item[] Justification: The Discussion section includes a Limitations paragraph covering the single-function specification scope, dependence on canonical programs, the limits of checking only constructed Lean obligations, and the growth of learned prompts.

\item {\bf Theory assumptions and proofs}
    \item[] Question: For each theoretical result, does the paper provide the full set of assumptions and a complete (and correct) proof?
    \item[] Answer: \answerNA{}.
    \item[] Justification: The paper does not claim new theoretical theorems. It introduces a representation, an evaluation protocol, and an empirical prompt-refinement system.

\item {\bf Experimental result reproducibility}
    \item[] Question: Does the paper fully disclose all the information needed to reproduce the main experimental results of the paper to the extent that it affects the main claims and/or conclusions of the paper?
    \item[] Answer: \answerYes{}.
    \item[] Justification: The Method and Experiments sections specify the benchmark, held-out five-fold protocol, compared systems, forward inputs, evaluation metrics, prompt-refinement procedure, model backends, API-cost accounting, and compute setup. The project site provides the implementation, prompts, generated artifacts, evaluation scripts, result summaries, and reproduction commands.

\item {\bf Open access to data and code}
    \item[] Question: Does the paper provide open access to the data and code, with sufficient instructions to faithfully reproduce the main experimental results, as described in supplemental material?
    \item[] Answer: \answerYes{}.
    \item[] Justification: The introduction links to a project site that contains the source code, prompt bundles, generated NLFP/formal-specification artifacts, evaluation scripts, result summaries, and instructions for reproducing the reported experiments.

\item {\bf Experimental setting/details}
    \item[] Question: Does the paper specify all the training and test details (e.g., data splits, hyperparameters, how they were chosen, type of optimizer) necessary to understand the results?
    \item[] Answer: \answerYes{}.
    \item[] Justification: The Experiments section specifies the five-fold cross-validation design, compared systems, model settings, remote-API setup, prompt-refinement rounds, few-shot baseline, and LLM-based prompt-refinement procedure used instead of gradient descent. \rev{Appendix~\ref{app:experimental-environment} states the fixed evaluator models, the remaining hyperparameters (provider-default temperature, at most five compilation-repair rounds, two few-shot examples, at most five refinement rounds), and the testcase construction (30 positive and 30 LLM-mutated negative testcases per task for evaluation, and 5 positive and 5 negative per task for refinement feedback). The released scripts and artifacts record the remaining low-level settings.}

\item {\bf Experiment statistical significance}
    \item[] Question: Does the paper report error bars suitably and correctly defined or other appropriate information about the statistical significance of the experiments?
    \item[] Answer: \answerYes{}.
    \item[] Justification: The paper reports full held-out aggregate rates over all 161 CLEVER instances under a leakage-free five-fold protocol and includes an appendix note on statistical reporting. \rev{Appendix~\ref{app:additional-experimental-analysis} reports paired significance tests on the per-task verification pass rate for the main RQ1 comparisons; other results are reported as aggregate rates without significance tests.}

\item {\bf Experiments compute resources}
    \item[] Question: For each experiment, does the paper provide sufficient information on the computer resources (type of compute workers, memory, time of execution) needed to reproduce the experiments?
    \item[] Answer: \answerYes{}.
    \item[] Justification: The Experimental Environment and Results sections state that experiments use official remote APIs, describe the 48-core x86-64 orchestration machine with 96GB memory and up to 64 parallel workers, and report \texttt{gpt-5.4} API costs from persisted usage logs. The released artifact records the exact commands and software environment used by the runners.

\item {\bf Code of ethics}
    \item[] Question: Does the research conducted in the paper conform, in every respect, with the NeurIPS Code of Ethics \url{https://neurips.cc/public/EthicsGuidelines}?
    \item[] Answer: \answerYes{}.
    \item[] Justification: The work studies automated formal-specification generation and evaluation on programming benchmark artifacts. It does not involve human subjects, sensitive personal data, surveillance, deception, or high-risk deployment.

\item {\bf Broader impacts}
    \item[] Question: Does the paper discuss both potential positive societal impacts and negative societal impacts of the work performed?
    \item[] Answer: \answerYes{}.
    \item[] Justification: The paper frames the work as an assistive tool for formal-specification drafting and proof-backed validation, while the Discussion limitations describe risks from learned executable checks, generated proof scripts, incomplete coverage, and evaluation blind spots.

\item {\bf Safeguards}
    \item[] Question: Does the paper describe safeguards that have been put in place for responsible release of data or models that have a high risk for misuse (e.g., pre-trained language models, image generators, or scraped datasets)?
    \item[] Answer: \answerNA{}.
    \item[] Justification: The paper does not release a high-risk generative model or scraped dataset. The new artifacts are prompts, generated specifications, evaluation code, and analysis artifacts.

\item {\bf Licenses for existing assets}
    \item[] Question: Are the creators or original owners of assets (e.g., code, data, models), used in the paper, properly credited and are the license and terms of use explicitly mentioned and properly respected?
    \item[] Answer: \answerYes{}.
    \item[] Justification: The paper cites CLEVER, the proof-assistant and library dependencies used in the benchmark instantiation, and related systems, and the release documentation records licenses and terms of use for benchmark data, proof-assistant dependencies, and remote model APIs.

\item {\bf New assets}
    \item[] Question: Are new assets introduced in the paper well documented and is the documentation provided alongside the assets?
    \item[] Answer: \answerYes{}.
    \item[] Justification: The paper introduces prompts, NLFP artifacts, evaluation scripts, proof/testcase artifacts, and generated specifications. The appendix documents representative NLFP and validation artifacts, and the project site documents schemas, prompt bundles, reproduction commands, generated artifacts, and expected outputs.

\item {\bf Crowdsourcing and research with human subjects}
    \item[] Question: For crowdsourcing experiments and research with human subjects, does the paper include the full text of instructions given to participants and screenshots, if applicable, as well as details about compensation (if any)?
    \item[] Answer: \answerNA{}.
    \item[] Justification: The work does not include crowdsourcing experiments or human-subject studies.

\item {\bf Institutional review board (IRB) approvals or equivalent for research with human subjects}
    \item[] Question: Does the paper describe potential risks incurred by study participants, whether such risks were disclosed to the subjects, and whether Institutional Review Board (IRB) approvals (or an equivalent approval/review based on the requirements of your country or institution) were obtained?
    \item[] Answer: \answerNA{}.
    \item[] Justification: The work does not involve human subjects and therefore does not require IRB approval.

\item {\bf Declaration of LLM usage}
    \item[] Question: Does the paper describe the usage of LLMs if it is an important, original, or non-standard component of the core methods in this research? Note that if the LLM is used only for writing, editing, or formatting purposes and does \emph{not} impact the core methodology, scientific rigor, or originality of the research, declaration is not required.
    \item[] Answer: \answerYes{}.
    \item[] Justification: LLMs are central to the method: they generate NLFPs and formal specs, judge semantic agreement, translate specs into Python assertions, and refine prompts from structured feedback. These uses are described in the Method and Experiments sections.

\end{enumerate}

\end{document}